\documentclass[10pt,conference,compsoc]{IEEEtran}
\ifdefined\pdfgentounicode\input{glyphtounicode}\pdfgentounicode=1\fi
\usepackage[T1]{fontenc}
\usepackage[utf8]{inputenc}
\usepackage{graphicx}
\usepackage{amsmath,amssymb}
\usepackage{booktabs}
\usepackage{multirow}
\usepackage{array}
\usepackage{xcolor}
\usepackage{balance}
\usepackage[hidelinks]{hyperref}
\usepackage{cite}
\usepackage{tikz}
\usetikzlibrary{positioning,arrows.meta,fit,backgrounds,calc}
\usepackage{pgfplots}
\pgfplotsset{compat=1.18}
\usepgfplotslibrary{groupplots}
\definecolor{pal0}{HTML}{2A78D6}\definecolor{pal1}{HTML}{EB6834}
\definecolor{pal2}{HTML}{1BAF7A}\definecolor{pal3}{HTML}{EDA100}
\definecolor{pal4}{HTML}{E87BA4}\definecolor{pal5}{HTML}{008300}
\definecolor{pal6}{HTML}{6250D6}
\AtBeginDocument{}
\newtheorem{proposition}{Proposition}

\newcommand{\CorpusN}{144}
\newcommand{\CorpusAttack}{61}
\newcommand{\CorpusDefence}{48}
\newcommand{\CorpusMeasure}{20}
\newcommand{\CorpusSurvey}{11}
\newcommand{\CorpusEcon}{4}

\newcommand{\SearlesN}{1,000}
\newcommand{\SearlesSamples}{3,000}
\newcommand{\SearlesMedian}{11.5}
\newcommand{\SolverParams}{643,936}
\newcommand{\TrainMinutes}{2.5}
\newcommand{\EoneInA}{99.9}

\newcommand{\EoneInC}{99.1}

\newcommand{\EoneGoneC}{1.0}
\newcommand{\EoneInD}{92.4}

\newcommand{\EoneZeroOnThree}{0.0}

\newcommand{\EoneTwoOnThree}{27.7}
\newcommand{\EoneThreeOnZero}{72.0}

\newcommand{\EoneGoneMax}{1.0}
\newcommand{\EoneFontDropMin}{25.2}
\newcommand{\EoneFontDropMax}{43.6}

\newcommand{\EonebNC}{0.0}

\newcommand{\EonebNF}{87.8}
\newcommand{\EtwoGtwoGoneFtZero}{0.4}
\newcommand{\EtwoGtwoGoneFtHundred}{57.7}

\newcommand{\EtwoGtwoGoneFtThousand}{86.9}
\newcommand{\EtwoGtwoGoneScThousand}{90.1}

\newcommand{\EtwoGoneGtwoFtThreeThousand}{81.1}
\newcommand{\EtwoGoneGtwoScThreeThousand}{88.4}
\newcommand{\EthreeSurZero}{98.7}

\newcommand{\EthreeSurEight}{0.7}
\newcommand{\EthreeTrEight}{83.8}

\newcommand{\EthreeTrSixteen}{38.2}
\newcommand{\EthreeMedSixteen}{76.4}

\newcommand{\EthreeFtSixteen}{80.0}
\newcommand{\EthreeFtCleanSixteen}{97.6}
\newcommand{\EthreePsnrSixteen}{27.3}
\newcommand{\VlmAccGemmaA}{90.7}
\newcommand{\VlmCIGemmaA}{84.9--94.4}

\newcommand{\VlmAccGemmaB}{76.7}
\newcommand{\VlmCIGemmaB}{69.3--82.7}

\newcommand{\VlmAccGemmaC}{45.3}
\newcommand{\VlmCIGemmaC}{37.6--53.3}

\newcommand{\VlmLatGemmaC}{2.08}
\newcommand{\VlmAccGemmaD}{6.0}
\newcommand{\VlmCIGemmaD}{3.2--11.0}

\newcommand{\VlmAccGemmaG}{28.0}
\newcommand{\VlmCIGemmaG}{21.4--35.7}

\newcommand{\VlmAccQwenA}{98.7}
\newcommand{\VlmCIQwenA}{95.3--99.6}

\newcommand{\VlmAccQwenB}{96.0}
\newcommand{\VlmCIQwenB}{91.5--98.2}

\newcommand{\VlmAccQwenC}{76.7}
\newcommand{\VlmCIQwenC}{69.3--82.7}

\newcommand{\VlmLatQwenC}{0.53}
\newcommand{\VlmAccQwenD}{23.3}
\newcommand{\VlmCIQwenD}{17.3--30.7}

\newcommand{\VlmAccQwenG}{46.0}
\newcommand{\VlmCIQwenG}{38.2--54.0}

\newcommand{\VlmN}{150}

\newcommand{\EfiveHumFifty}{3.3}

\newcommand{\EfiveDelayGapFifty}{3.1}

\newcommand{\EfiveFarmGapFifty}{32.6}

\newcommand{\EfivePoolFullFifty}{57.3}

\newcommand{\EfivePersFullFifty}{0.8}

\newcommand{\TauOneFifty}{1.02}
\newcommand{\KFourFifty}{25}
\newcommand{\AFiveFifty}{50}

\newcommand{\SSixFifty}{0.58}

\newcommand{\OnlineStreams}{4,200}

\newcommand{\MonitorRate}{414}
\newcommand{\TputDirect}{1,876}

\newcommand{\TputBound}{24.8}

\newcommand{\KeysNoMon}{23}
\newcommand{\KeysBound}{1,682}

\newcommand{\MedAlarmCrnnFifty}{1}
\newcommand{\MedAlarmQwenFifty}{2}
\newcommand{\MedAlarmGemmaFifty}{26}

\newcommand{\EfiveHumNoSixFifty}{0.7}
\newcommand{\EfiveHumNoSixHundred}{0.8}
\newcommand{\EfiveSigUpSplits}{9}
\newcommand{\EfiveBigSplits}{9}
\newcommand{\WilsonMaxHalf}{0.7}
\newcommand{\SigmaCalRange}{0.39--0.46}

\newcommand{\RlPoolFullFifty}{0.7}

\newcommand{\BoundRatio}{76}

\newcommand{\MisSigHiFifty}{2.6}

\newcommand{\MisGapLoFifty}{100.0}

\newcommand{\HomHumHetHundred}{15.3}
\newcommand{\HomPersFullHundred}{100.0}

\newcommand{\EthreeQuantDiff}{0.6}
\newcommand{\EthreeTrSixteenRange}{29.3--45.2}

\newcommand{\EtwoGtwoGoneScHundred}{0.0}

\newcommand{\EtwoMimicAcc}{86.9}
\newcommand{\EoneLtwoOnA}{99.2}
\newcommand{\EoneLtwoOnB}{96.2}
\newcommand{\EoneMsSec}{0.0002}
\newcommand{\EoneThreeRange}{91.6--93.2}

\newcommand{\MktServices}{five}
\newcommand{\MktTextLo}{0.30}
\newcommand{\MktTextHi}{2}
\newcommand{\MktVtwoLo}{0.60}
\newcommand{\MktVtwoHi}{2.89}
\newcommand{\MktIpLo}{0.30}
\newcommand{\MktIpHi}{2.70}
\newcommand{\MktLabelLo}{0.03}
\newcommand{\MktLabelHi}{0.20}
\newcommand{\MktBuyLo}{300}
\newcommand{\MktBuyHi}{2,000}
\newcommand{\MktKeysLo}{17}
\newcommand{\MktKeysHi}{151}

\newcommand{\RealBudget}{0.1} %
\newcommand{\RealHum}{0.8} %
\newcommand{\RealPool}{42.7} %
\newcommand{\RealFarm}{15.9} %
\newcommand{\RealCrnn}{100.0} %
\newcommand{\RealCalStreams}{20,000} %
\newcommand{\FltMissHumFive}{0.8} %
\newcommand{\FltDelayHumFive}{0.8} %
\newcommand{\FltShTwoHumFive}{70.7} %
\newcommand{\FltShFiveHumFive}{100.0} %
\newcommand{\TvNoise}{0.04} %
\newcommand{\TvPersHum}{0.03} %
\newcommand{\TvPersFullAcc}{0.84} %
\newcommand{\TvPoolSd}{0.65} %
\newcommand{\TvFarmSd}{0.59} %
\newcommand{\TvDelaySd}{1.00} %
\newcommand{\GapKeysOneMin}{841} %
\newcommand{\GapKeysThirtyMin}{4,204} %

\newcommand{\TauTwoFifty}{2.24}
\newcommand{\KapThreeFifty}{0.03}

\begin{document}
\bstctlcite{IEEEexample:BSTcontrol}

\title{When CAPTCHA Bots Behave Like Humans:\\ Limits of Server-Side Detection}

\author{
\IEEEauthorblockN{Nikolaos Kekatos\IEEEauthorrefmark{1},
Theodoros Nestoridis\IEEEauthorrefmark{1},
Georgios Koutidis\IEEEauthorrefmark{1},\\
Mihaela Curca\IEEEauthorrefmark{2},
Alexios Lekidis\IEEEauthorrefmark{3} and
Tom Nianios\IEEEauthorrefmark{1}}
\IEEEauthorblockA{\IEEEauthorrefmark{1}Clone Systems, Larnaca, Cyprus\\
\{nkekatos, tnestoridis, gkoutidis, tnianios\}@clone-systems.com}
\IEEEauthorblockA{\IEEEauthorrefmark{2}Romanian National Cyber Security Directorate (DNSC), Bucharest, Romania\\
mihaela.curca@dnsc.ro}
\IEEEauthorblockA{\IEEEauthorrefmark{3}University of Thessaly, Larissa, Greece\\
alekidis@uth.gr}
}

\maketitle
{\renewcommand{\thefootnote}{}\footnotetext{\copyright~2026 IEEE. Personal use of this material is permitted. Permission from IEEE must be obtained for all other uses, in any current or future media, including reprinting/republishing this material for advertising or promotional purposes, creating new collective works, for resale or redistribution to servers or lists, or reuse of any copyrighted component of this work in other works. This work has been accepted for publication in the workshop proceedings of the 2026 IEEE International Conference on Big Data (BigData 2026), 3rd Workshop on Big Data Analysis and Illicit Trends (BANDIT 2026).}}

\begin{abstract}
AI models now solve many deployed CAPTCHAs, so a correct answer no longer
shows that a person answered. A site that serves its own challenges can
still look at how the answers arrive. Its server records when each
challenge was answered, how long the client took and whether the answer
was correct. We study how well bots can be detected from these records
when the attacker makes its bot's timing look human. We measure what
low-budget trained solvers and a local vision-language model achieve on
text CAPTCHAs and use the results to define simulated attackers. Our
detector is a runtime monitor that checks simple properties of each
client, such as a minimum solving time and a maximum number of challenges
per hour. It is calibrated on public human solving times. The monitor
catches every bot that does not slow down to a human pace, and many bots
that copy the solving times of many people. A bot that copies the solving
times and accuracy of a single person cannot be told apart from that
person by any detector over these records. The server can then only cap
the challenges per client, so the attacker needs many more accounts or
addresses. All human data in the evaluation are simulated from a model of
a public human study.
\end{abstract}


\section{Introduction}
\label{sec:intro}

A CAPTCHA (Completely Automated Public Turing test to tell Computers and
Humans Apart) is a test that a human passes and a program fails, built on a
problem that the AI of its time could not
solve~\cite{vonahn2003captcha}. Each advance in machine perception
has made the CAPTCHAs built on the solved problem
obsolete~\cite{guerar2021csur,dionysiou2020sok}. Text
CAPTCHAs fell to convolutional networks~\cite{goodfellow2014multidigit}, audio fell to off-the-shelf
speech recognition~\cite{bock2017uncaptcha,solanki2017aisec}, and image
selection to object detectors~\cite{hossen2020object,plesner2024breaking}.
Since 2023, multimodal large language models (MLLMs) and agents also
attack the reasoning puzzles designed to replace
them~\cite{teoh2025halligan,qi2026viper,luo2025opencaptchaworld}.

CAPTCHAs still guard account creation, ticket sales, comment forms and
login flows~\cite{searles2023empirical}, and solving services sell their
circumvention~\cite{motoyama2010recaptchas,weng2019understanding}. In 2026
these services charge \$\MktTextLo{} to \$\MktTextHi{} per thousand text
CAPTCHAs (Section~\ref{sec:review}).
The same capability is dual use, since cyber threat intelligence (CTI)
crawlers must pass the CAPTCHAs of dark-web
markets~\cite{zhang2022dwgan,fehrensen2026darknet}.

If a program answers a CAPTCHA correctly, the answer alone no longer tells
the site whether a person or a program solved it. What can still differ is
how the answer is produced, for example how long it
takes~\cite{rmus2026process}. A site that serves its own challenges, such
as a forum, a legacy web form or a dark-web market, can record three facts
for every challenge: when it was answered, how long the client took, and
whether the answer was correct~\cite{arai2021precursory}. The site groups
these records by client. We call the unit of grouping a \emph{key}. A key
can be an account, a session or an IP address range.

In this paper, we study how far a server can tell bots from people using
only these records, when the attacker also controls the timing of its bot
to look human~\cite{iliou2021gan,iliou2022drl}. We consider attackers of
increasing skill. The simplest submit answers as fast as their solver
produces them. Others add a fixed delay, forward the challenge to paid
human workers~\cite{motoyama2010recaptchas,egele2010captcha}, copy the
solving times of many people, or imitate the solving times of one
person. The detector is a runtime monitor. Runtime verification (RV)
checks a formal property over a stream of events while the stream is
produced~\cite{leucker2009brief,bartocci2018lectures}. Our monitor checks
six simple properties of each key, such as a minimum solving time and a
maximum number of challenges per hour. In earlier work, we applied
hierarchical RV to security monitoring~\cite{kekatos2026csr,kekatos2027ares,kekatos2026critis}
and to tool-using LLM agents~\cite{kekatos2026agentrv}, and mined
explainable detection rules from network captures~\cite{sinha2026csr}.
We also studied AI-assisted security information and event management
(SIEM) operations~\cite{koutidis2026guardrails,koutidis2026crasiem} and
built threat-intelligence and dark-web monitoring
pipelines~\cite{kekatos2026cti,kekatos2026cyberbridge}.

We pose three research questions. RQ1 asks how much the usual defences
(harder distortion, adversarial noise, a change of scheme) cost a
low-budget solver, and how well a vision-language model (VLM) reads the
same CAPTCHAs without training. RQ2 asks whether a monitor over timing,
correctness and rate detects these solvers while it flags at most 1\% of
human keys. RQ3 asks what remains detectable when the bot imitates human
timing. We answer RQ1 with four solver experiments, whose measured
accuracy and speed define the attackers for RQ2 and RQ3. We answer RQ2
and RQ3 by calibrating the monitor on public human solving
times~\cite{searles2023empirical} and testing it on people who were not
used for calibration and on the simulated attackers.

The study finds that the monitor catches every bot that does not slow
down to a human pace within 30 challenges per key, while it flags fewer
than 1\% of people. It also catches \RealPool\% of bots that copy the
solving times of many people, because one key then shows more spread in solving time
than one person shows. A bot that imitates the solving times of a single
person, and is as accurate as a person, cannot be told apart by any
detector that sees only these records (Proposition~\ref{prop:indist}).
Against such a bot, the server can only cap the number of challenges per
key and hour. We compute how many keys the attacker then needs. The human
solving data cover only three challenges per person, so all human streams
in the evaluation are generated from a model fitted to these data.

Section~\ref{sec:review} reviews CAPTCHA solvers and defences and states
the threat model. Section~\ref{sec:monitor} defines the problem and the
monitor. Section~\ref{sec:study} describes the experiments, and
Section~\ref{sec:results} reports the results. Section~\ref{sec:discussion}
discusses limitations, and Section~\ref{sec:conclusion} concludes.

\section{Background and Threat Model}
\label{sec:review}

This section reviews published work on CAPTCHA security. The review has
two parts. The first covers attacks, meaning programs that solve each
family of CAPTCHA, and asks how well they succeed. The second covers
solving services and defences, meaning what solving costs and how sites
detect or block automated solving. Table~\ref{tab:sota} summarises the
first part. Each row is one CAPTCHA family, the middle column quotes
attack success rates from the primary sources, and the last column gives
our reading of the state of that family. The review shows that solving accuracy no longer protects most
families, and that server-side detection rarely has a stated error rate.

The literature search ran in October 2026 in three slices: (A) text
and audio solving and surveys, (B) image, behavioural, slider, game and
risk-score challenges and large language model (LLM), VLM and agent solvers,
and (C) the circumvention economy, server-side detection, tokens and
adversarial CAPTCHAs. Each slice combined arXiv and Crossref keyword queries
with snowballing from the surveys~\cite{guerar2021csur,dionysiou2020sok,tariq2023survey}.
A language-model assistant ran the queries and proposed candidate works
(see the Acknowledgment). Every included work was checked against
Crossref, the arXiv API, the publisher page, rfc-editor.org or the IETF
datatracker, and every number quoted here is taken from the primary
source. The slices held 56, 61 and 53 works.
The merged corpus holds \CorpusN{} publications (\CorpusAttack{} attacks,
\CorpusDefence{} defences, \CorpusMeasure{} measurement studies, \CorpusSurvey{}
surveys, \CorpusEcon{} economic analyses), released with the code and results,\footnote{\url{https://github.com/nikos-kekatos/captcha-server-side-detection}} and the reference list cites the 75 corpus works discussed.
The status in Table~\ref{tab:sota} is \emph{high success} if a published attack
exceeds 50\% per challenge on at least one evaluated deployed scheme,
\emph{varies by task and model} if it does so only on benchmarks, \emph{contested} if
both evasion and detection report success, and \emph{open} otherwise. It refers only to the cited studies.

\begin{table*}[t]
\centering
\caption{Representative results per CAPTCHA family quoted from the primary sources, and status in October 2026. $^{\mathrm{D}}$ challenges of a deployed scheme (live or collected), $^{\mathrm{B}}$ benchmark, laboratory or synthetic data, $^{\dag}$ arXiv preprint.}
\label{tab:sota}
\footnotesize
\setlength{\tabcolsep}{4pt}
\newcommand{\tD}{$^{\mathrm{D}}$}\newcommand{\tB}{$^{\mathrm{B}}$}\newcommand{\tA}{$^{\dag}$}
\begin{tabular}{@{}>{\raggedright\arraybackslash}p{2.1cm}>{\raggedright\arraybackslash}p{12.6cm}>{\raggedright\arraybackslash}p{2.3cm}@{}}
\toprule
\textbf{Family} & \textbf{Representative reported results} & \textbf{Status} \\
\midrule
Distorted text & EZ-Gimpy 92\%\tD~\cite{mori2003gimpy}; 13 of 15 site schemes\tD~\cite{bursztein2011textccs}; synthetic reCAPTCHA 99.8\%\tB\tA~\cite{goodfellow2014multidigit}; Sohu 92\%\tD~\cite{ye2018ccs}; anti-segmentation broken\tD~\cite{zi2020tifs}; few labels~\cite{tian2020www,deng2022threee}; dark-web markets 94.4\%\tD~\cite{zhang2022dwgan} & high success \\
Audio & 71\%\tD~\cite{tam2008audio}; reCAPTCHA 85.15\%\tD~\cite{bock2017uncaptcha}; up to 98.3\%\tD~\cite{solanki2017aisec}; about 1\,s\tD~\cite{aubry2025audio}; audio LLMs\tD\tA~\cite{ding2026illusion} & high success \\
Image selection & Asirra 10.3\%\tD~\cite{golle2008asirra}; 70.78\%\tD~\cite{sivakorn2016robot}; 83.25\%\tD~\cite{hossen2020object}; hCaptcha 95.93\%\tD~\cite{hossen2021hcaptcha}; reCAPTCHA~v2 100\%\tD~\cite{plesner2024breaking}; local models 92.6\%\tD\tA~\cite{sivakorn2026robotvisions} & high success \\
Behavioural, risk score & reCAPTCHA v3 97.4\%\tB\tA~\cite{akrout2019recaptchav3}; evasion~\cite{iliou2021gan,iliou2022drl,liu2024dmtg}; detection 93\%\tB~\cite{acien2022becaptchamouse}; AUC 0.88\tB\tA~\cite{rmus2026process} & contested \\
Slider, game & 10 providers near human-labour success\tD~\cite{weng2019understanding}; gap localisation~\cite{wu2020resnet}; game CAPTCHAs\tB~\cite{mohamed2014threeway,mohamed2017dcg} & high success \\
Reasoning, interactive & Tencent VTT 88.0\%\tD~\cite{gao2021visualreasoning}; 63.5\%~\cite{deng2025oedipus}; 70.6\% in the wild\tD~\cite{teoh2025halligan}; up to 93.2\%\tD\tA~\cite{qi2026viper}; agents 40.0\% vs.\ humans 93.3\%\tB\tA~\cite{luo2025opencaptchaworld}; up to 90\%\tB\tA~\cite{liu2026nextgen}; 71.0\% real-world\tD\tA~\cite{wang2026captchamind} & high success (visual); varies by task and model (interactive) \\
New designs & LLMs deceived 100\%, humans 86.95\%\tB\tA~\cite{ding2025illusion}; best MLLM 31.0\%\tB\tA~\cite{kharlamova2025spatial}; humans 99.6\% vs.\ agents 16.8\%\tB\tA~\cite{zhang2026mvcap} & open \\
\bottomrule
\end{tabular}
\end{table*}

\subsection{Solvers by Challenge Family}

Text attacks moved from shape matching and
segmentation~\cite{mori2003gimpy,yan2008ccs,chellapilla2004nips,bursztein2011textccs}
to end-to-end networks~\cite{bursztein2014endnigh,goodfellow2014multidigit,zi2020tifs}.
The usual solver is a convolutional neural network (CNN) with a recurrent
decoder trained with connectionist temporal classification
(CTC)~\cite{graves2006ctc,shi2017crnn}. Synthetic data and transfer learning
reduce the labels it needs~\cite{ye2018ccs,tian2020www,deng2022threee}, and
multimodal LLMs read text CAPTCHAs without training~\cite{wang2025cognition}.
Audio challenges remain for accessibility~\cite{w3c2021captcha,bursztein2010humans}
and fell to speech
recognition~\cite{tam2008audio,bock2017uncaptcha,solanki2017aisec,aubry2025audio}.
Adversarial and illusion designs resist only the models they were tested
against~\cite{abdullah2023attacks,ding2026illusion}.
Image selection fell to classifiers and object detectors, which now run
locally~\cite{golle2008asirra,sivakorn2016robot,hossen2020object,hossen2021hcaptcha,plesner2024breaking,sivakorn2026robotvisions}.
Behavioural schemes face generated mouse
trajectories~\cite{akrout2019recaptchav3,iliou2021gan,iliou2022drl,liu2024dmtg},
which detectors answer with neuromotor features~\cite{acien2022becaptchamouse}.
Slider and game CAPTCHAs fall to gap localisation and dictionary
attacks~\cite{weng2019understanding,wu2020resnet,mohamed2014threeway,mohamed2017dcg}.
Reasoning CAPTCHAs fell to decomposition attacks~\cite{gao2021visualreasoning,deng2025oedipus}
and then to agents~\cite{teoh2025halligan,fehrensen2026darknet,wang2026captchamind}.
For risk scoring, the authenticity of the execution environment matters
more than agent behaviour~\cite{ousat2026brokengates}, and LLM web agents
remain distinguishable by fingerprinting~\cite{fayolle2026webagents}.

\subsection{Solving Services and Defences}

Before deep learning, attackers paid people to solve CAPTCHAs. In 2010,
seven of eight solving services returned 86\% to 89\% correct answers
with a median latency of 14\,s, for \$1 to \$20 per
thousand~\cite{motoyama2010recaptchas}.
On 21 October 2026, the four of \MktServices{} services that quote
US-dollar prices charged \$\MktTextLo{} to \$\MktTextHi{} per thousand
text CAPTCHAs and \$\MktVtwoLo{} to \$\MktVtwoHi{} per thousand
reCAPTCHA~v2 tokens (sources in the repository). Account merchants solved
CAPTCHAs for 35\% of the accounts they sold~\cite{thomas2013trafficking}.
The cost to legitimate users is also large. A live study of
reCAPTCHA~v2 puts it at 819 million hours~\cite{searles2025understanding}.

Defences take three forms. \textit{Adversarial CAPTCHAs} add small
perturbations that confuse a solver but not a
person~\cite{osadchy2017deepcaptcha,shi2022adversarial,shao2022rtc}.
Filtering and adversarial training remove much of this
effect~\cite{shi2022adversarial,xu2023advsurvey}. \textit{Server-side
detection} looks at how the client behaves instead of at its answer. It
uses fingerprints of the Transport Layer Security (TLS) connection, the
headers and the browser~\cite{vastel2020fpcrawlers,azad2020webrunner},
web logs and mouse movements~\cite{iliou2019towards}, and time series of
CAPTCHA access logs~\cite{arai2021precursory}. One design bounds the
response time, so that relaying the challenge to a human worker takes
too long~\cite{uzun2018rtcaptcha}. \textit{Tokens and cost gates} replace
the puzzle. The client shows an attestation or pays a cost instead.
Examples are Privacy Pass tokens~\cite{davidson2018privacypass,davidson2024rfc9576},
rate proofs from a trusted execution environment
(TEE)~\cite{nakatsuka2021cacti}, reasoning puzzles that make AI agents
spend compute~\cite{kumar2025throttling}, signed identities for
bots~\cite{meunier2026webbotauth} and personhood
credentials~\cite{adler2024personhood}.

\label{sec:challenges}

Taken together, the literature shows that recognition puzzles no longer
separate people from programs. Newer reasoning and interactive puzzles
hold only against the models that existed when they were tested. The
defences that still work look at the session, the device or the cost of
an attempt. Several questions remain open. Studies measure success in different
ways, with targets from 1\% to $10^{-6}$ per
challenge~\cite{bursztein2011textccs,yan2008ccs,shao2022rtc}. Attacks
succeed more often on synthetic CAPTCHAs than on live
ones~\cite{noury2020deepcaptcha,ye2018ccs,bursztein2014endnigh}.
Defences are rarely tested against an attacker who
adapts~\cite{shi2022adversarial,xu2023advsurvey}, and new designs only
against the models of their
time~\cite{zhang2026mvcap,kharlamova2025spatial,liu2026nextgen}. Few
studies report how long people take to solve CAPTCHAs, and fewer report
how much this varies~\cite{searles2023empirical,bursztein2010humans}.
Solving farms pass any test that a person
passes~\cite{motoyama2010recaptchas,egele2010captcha,uzun2018rtcaptcha},
and server-side detectors are published without a false-positive
rate~\cite{iliou2019towards,arai2021precursory,azad2020webrunner}.
Further questions concern AI agents that act for
users~\cite{fayolle2026webagents,meunier2026webbotauth}, attestation that
concentrates trust in a few
issuers~\cite{davidson2018privacypass,nakatsuka2021cacti,adler2024personhood}
and audio CAPTCHAs kept for
accessibility~\cite{solanki2017aisec,w3c2021captcha,gaggi2022accessibility}.

This paper measures server-side detection at a stated false-positive
rate, calibrated on human data, against attackers built from solver
measurements.

\subsection{Threat Model}
\label{sec:threat}

The defender serves text CAPTCHAs and logs, for every challenge issued to
a key, the answer time, the solve latency and the correctness. It has no
client-side telemetry. The attacker controls the client, may train
solvers on CAPTCHAs it harvests and labels, may buy labels from a solving
service, may inject delays, may submit wrong answers on purpose, and may
know the published human latency distribution. Sites that use reCAPTCHA,
hCaptcha, Arkose Labs or Cloudflare Turnstile receive only a token or a
score, so the monitor applies to sites that serve their own challenges.
All CAPTCHAs in this study are generated locally, and no live service is
queried.

\section{Detection Problem and Runtime Monitor}
\label{sec:monitor}

In this section, we define the detection problem, present the runtime
monitor that we evaluate, and state when no detector over the same
records can tell bots from people.

\subsection{Problem Definition}
\label{sec:problem}

Each challenge answered on a key produces one event $e_i=(t_i,L_i,c_i)$.
Here $t_i$ is the time at which the answer arrives, $L_i$ is the solve
latency (the time from issuing the challenge to the answer), and
$c_i\in\{0,1\}$ records whether the answer is correct. The events of one
key form a stream $e_1,e_2,\ldots$, and the server sees each event when it
happens. We write $X_n=(e_1,\ldots,e_n)$ for the first $n$ events of a key.

The first $n$ events of a randomly chosen human key follow a distribution
$P_H$, and those of an attacker key follow a distribution $P_A$ that
depends on the attacker's solver and timing strategy. A detector reads a
stream event by event and may flag the key after any event. Its
false-positive rate and detection rate over the first $n$ events are
\begin{align*}
\mathrm{FPR}_n &= \Pr_{X_n\sim P_H}[\text{key flagged within } n \text{ events}],\\
\mathrm{DR}_n &= \Pr_{X_n\sim P_A}[\text{key flagged within } n \text{ events}].
\end{align*}
The defender does not know $P_H$, but it has calibration streams from
people. The problem is to choose a detector from these streams such that
$\mathrm{FPR}_n\le\alpha$ for a budget $\alpha=1\%$ and $\mathrm{DR}_n$ is as
large as possible for each attacker. We estimate $\mathrm{FPR}_n$ on
\emph{held-out} people, whose data were not used for calibration. A
second quantity matters when detection fails. If the server caps the
number of challenges per key and hour, the attacker obtains at most a
fixed number of correct solves per key and hour, and needs more keys for
the same volume.

\subsection{Runtime Monitor}

Our detector is a runtime monitor over six properties
(Table~\ref{tab:props}). Each property states a condition that people
normally satisfy, and the monitor flags a key at the first event that
violates any of them. Each property targets one kind of bot.

\begin{table*}[t]
\centering
\caption{The six monitor properties. Each threshold is calibrated on human streams. The values are those of the first participant split at $n=50$.}
\label{tab:props}
\footnotesize
\setlength{\tabcolsep}{4pt}
\begin{tabular}{@{}lll>{\raggedright\arraybackslash}p{6.2cm}>{\raggedright\arraybackslash}p{4.6cm}@{}}
\toprule
\textbf{ID} & \textbf{Checks} & \textbf{Condition} & \textbf{In words} & \textbf{Targets} \\
\midrule
P1 & speed & $L_i\ge\tau_1$ & every answer takes at least $\tau_1=\TauOneFifty$\,s & bots that answer at machine speed \\
P2 & speed & $\mathrm{med}_w L\ge\tau_2$ & the median of the last 5 latencies is at least $\tau_2=\TauTwoFifty$\,s & bots that are fast with occasional slow answers \\
P3 & regularity & $\mathrm{CV}_w L\ge\kappa_3$ & the last 5 latencies vary by at least $\kappa_3=\KapThreeFifty$ of their mean & bots with a constant delay \\
P4 & rate & $\#_{1\,\mathrm{h}}\,e\le k_4$ & at most $k_4=\KFourFifty$ challenges in the past hour (enforced) & bots that solve at volume \\
P5 & accuracy & $\sum_{j\le n} c_j\le a_5$ & at most $a_5$ correct answers in the first $n$ & solvers more accurate than people \\
P6 & dispersion & $\mathrm{SD}_n \log L\le s_6$ & the spread of log latency over the first $n$ events is at most $s_6=\SSixFifty$ & keys that mix the solving times of many people \\
\bottomrule
\end{tabular}
\end{table*}

In Table~\ref{tab:props}, $\mathrm{med}_w$ and $\mathrm{CV}_w$ are the median
and the coefficient of variation (standard deviation divided by mean) of
the last $w=5$ latencies, $\#_{1\,\mathrm{h}}\,e$ counts the events of the
past hour, and $\mathrm{SD}_n$ is the standard deviation over the first $n$
events. P1 to P4 are checked after every event, P2 and P3 once five events
exist, and P5 and P6 when the key reaches $n$ events. Each property is a
past-time formula of the form $\Box\varphi$ (``$\varphi$ has held at every
event so far''). A flag raises an alert to the security operations centre
(SOC). The rate bound P4 is also enforced. The server issues no further
challenge to a key that has reached $k_4$ in the past hour, while the
other properties only alert.

An event-by-event monitor in the style of
MonPoly~\cite{basin2015monitoring} and RTLola~\cite{faymonville2019streamlab}
keeps only a few values per key, gives the same verdicts as the batch
evaluator of the experiments on all \OnlineStreams{} streams compared, and
processes about \MonitorRate{} thousand events per second on one core.

\textit{Calibration.} Runtime verification guarantees that the properties are evaluated
correctly on every prefix of the stream. How well the properties separate
people from bots depends on the thresholds. Each threshold is set on the
calibration streams so that one sixth of the 1\% budget of human keys
violates it. By the union bound, the monitor then flags at most 1\% of
human keys if the calibration streams represent the human population.
The thresholds are set separately for each horizon $n$, so each $n$
defines one monitor. Section~\ref{sec:humanmodel} describes the human
model behind the calibration streams.

\textit{Example.} Consider three keys, the thresholds of Table~\ref{tab:props} and
illustrative latencies. A person answers five challenges
several minutes apart with latencies of 9.1, 14.6, 8.0, 12.2 and 19.5\,s.
Every latency exceeds $\tau_1$, the median of 12.2\,s exceeds $\tau_2$,
the coefficient of variation of 0.33 exceeds $\kappa_3$, and five
challenges stay below $k_4$, so the key is not flagged. A bot with a
neural solver answers its first challenge after 0.6\,s. This violates P1,
and the key is flagged at the first event. A second bot waits a random
6 to 12\,s before each answer. Its latencies pass P1 and P2, and their
coefficient of variation of about 0.2 passes P3. It starts the next
challenge one second after each answer, so it submits about six
challenges per minute. Its 26th challenge arrives within five minutes,
which violates P4. The bot is flagged, and the server stops issuing
challenges to the key for the rest of the hour. If it waits minutes between challenges, as people do, it is caught only
rarely (Section~\ref{sec:results}).

\subsection{Limits of Detection}

If an attacker's streams have exactly the human distribution, no rule over
the same records separates them from people.

\begin{proposition}\label{prop:indist}
Let $X_n$ be the first $n$ events of a key, with distribution $P_H$ for a
human key under the model and $P_A$ for an attacker key, and assume
$P_A=P_H$. Then every detector, given as a measurable rule that flags a
stream $x$ with probability $\delta(x)\in[0,1]$, flags attacker and human
keys with equal probability.
\end{proposition}
\begin{IEEEproof}
A key whose stream has distribution $P$ is flagged with probability
$\mathbb{E}_P[\delta(X_n)]=\int\delta\,dP$. Since $P_A=P_H$, the two
integrals are equal.
\end{IEEEproof}

The result is elementary. It states when no detector over these records,
learned classifiers included, flags attackers more often than people. It does not cover device, token or network signals. For distributions that are close but not equal,
the same argument gives $\mathrm{DR}_n\le\mathrm{FPR}_n+\mathrm{TV}(P_A,P_H)$,
where TV is the total-variation distance. A detector can therefore beat
its false-positive rate only by as much as the two distributions differ.
Section~\ref{sec:res-evasion} estimates this distance for each attacker.
An attacker with $P_A=P_H$ also keeps the human challenge rate, so the cap
P4 still limits its solves per key.

\section{Experimental Methodology}
\label{sec:study}

We run five experiments (Table~\ref{tab:exps}). E1 to E4 measure what
low-budget solvers achieve on locally generated text CAPTCHAs and answer
RQ1. Their measured accuracy and latency define the attacker profiles for
E5, which tests the monitor of Section~\ref{sec:monitor} and answers RQ2
and RQ3.

\begin{table*}[t]
\centering
\caption{Summary of the experiments: question, setup, research question answered and main finding.}
\label{tab:exps}
\footnotesize
\setlength{\tabcolsep}{4pt}
\begin{tabular}{@{}l>{\raggedright\arraybackslash}p{4.9cm}>{\raggedright\arraybackslash}p{5.6cm}c>{\raggedright\arraybackslash}p{4.4cm}@{}}
\toprule
\textbf{Exp.} & \textbf{Question} & \textbf{Setup} & \textbf{RQ} & \textbf{Main finding} \\
\midrule
E1 & Does harder distortion stop a trained solver? & CRNN per level L0--L3, tested on all levels, other fonts and G1 & 1 & little, if trained on the deployed level \\
E1b & How many labels does a solver need? & CRNN on L3 with 250 to 10,000 labels & 1 & thousands when trained from scratch \\
E2 & What does a change of scheme cost? & transfer between G1 and G2, then 100 to 3,000 bought labels & 1 & 100 labels recover much accuracy \\
E3 & Do adversarial CAPTCHAs stop other solvers? & PGD against a defender model, independent attacker solver & 1 & weakly; filtering and fine-tuning recover \\
E4 & Can a VLM read them without training? & two local VLMs, zero-shot, on L0--L3 and G1 & 1 & yes, with accuracy falling with hardening \\
E5 & Does the monitor separate bots from people? & monitor on held-out people and 13 attacker variants & 2, 3 & unpaced bots yes; person mimics no \\
\bottomrule
\end{tabular}
\end{table*}

\subsection{Solver Experiments}

G2 is our parameterised generator. It renders 4 to 6 characters from a
31-symbol alphabet (digits 2--9 and upper-case letters without I, L and
O) at $48\times160$ pixels in grey scale. Hardening level L0 renders
upright, separated glyphs. L1 adds rotation up to $\pm15^\circ$, tighter
spacing, one occluding arc and 100 noise dots. L2 adds rotation up to
$\pm25^\circ$, touching glyphs, two arcs, clutter circles, 250 dots, an
elastic warp and blur. L3 raises each of these (rotation $\pm35^\circ$,
overlapping glyphs, four arcs, 500 dots, stronger warp). These are the
usual text-CAPTCHA hardening features~\cite{bursztein2011textccs,chellapilla2004nips}. Six system
fonts are used for training and four different fonts are held out. G1 is
the open-source \texttt{captcha} Python library, a scheme whose rendering
the solver author does not control.

The solver is a convolutional recurrent neural network
(CRNN)~\cite{shi2017crnn} with four convolution blocks, a bidirectional
gated recurrent unit (GRU) layer with 128 units per direction and a
linear layer, trained with connectionist temporal classification
(CTC)~\cite{graves2006ctc} (\SolverParams{} parameters). It
uses AdamW (peak learning rate $2\cdot10^{-3}$, batch size 128) without
geometric augmentation, and trains on 20,000 CAPTCHAs in about
\TrainMinutes{} minutes on a laptop GPU. The
metric is exact-match accuracy over 2,000 test CAPTCHAs per test set, with
different generator seeds for training, test and fine-tuning sets. Each
configuration is trained with three seeds, and each seed also draws a new
training set.

\textit{E1, hardening.} One solver per level (20,000 training CAPTCHAs),
tested on all four levels with training fonts, on all four levels with
held-out fonts, and on G1.
\textit{E1b, sample efficiency.} Solvers for L3 trained on 250, 1,000,
2,000, 5,000 and 10,000 CAPTCHAs, each with about 1,800 optimiser steps.
\textit{E2, cross-scheme transfer.} A solver trained on a mixture of G2
levels is applied to G1, and a solver trained on G1 is applied to G2 L2
with held-out fonts. Each is then fine-tuned on $k\in\{100,300,1000,3000\}$
labelled target CAPTCHAs (about 600 steps at learning rate
$5\cdot10^{-4}$), which models labels bought from a solving service, and
compared with a solver trained from scratch on the same labels (about
1,800 steps).
\textit{E3, adversarial CAPTCHAs.} The defender perturbs L2 test
CAPTCHAs with $L_\infty$ projected gradient descent (PGD)~\cite{madry2017pgd}
(10 steps of size $2.5\epsilon/10$ from a random start,
$\epsilon\in\{2,4,8,16\}/255$) against its own surrogate
solver, maximising the CTC loss of the true label. The attacker uses an
independently trained solver (other seed and data), optionally with a
$3\times3$ median filter or 8-level quantisation, or fine-tunes it on
1,000 labelled adversarial CAPTCHAs served by the defender, mixed with
1,000 clean ones (about 1,240 steps). Three defender and attacker seed pairs are used.
\textit{E4, zero-shot VLMs.} Two open-weight vision-language models,
Qwen3.5 (9B parameters) and Gemma~3 (4B), both 4-bit quantised and served
locally by Ollama, read the first \VlmN{} CAPTCHAs of each E1 test set
(L0--L3 and G1). Each CAPTCHA is sent at twice its size with a fixed
transcription prompt at temperature 0, without examples.

\subsection{Human Model and Simulated Attackers}
\label{sec:humanmodel}

Measured inputs are the solver accuracy and latency of E1--E4 and the
original human solving times. Long human sessions, human correctness, the
gaps between challenges and the attacker overhead and farm timing are
modelled. Proposition~\ref{prop:indist} is analytical.

\textit{Human data and model.} Human latencies come from the public raw
data of Searles et al.~\cite{searles2023empirical}, who recorded the
solving time of \SearlesN{} crowd workers on three distorted-text
CAPTCHAs each (simple, moving, masked; median \SearlesMedian{}\,s over all
\SearlesSamples{} times).\footnote{\url{https://github.com/sprout-uci/captcha-study}, commit 283e3ce.}
A human key is one participant with log-normal latencies around the
participant's own log-mean and the pooled within-participant log-SD after
removing the CAPTCHA-type effect, estimated on the calibration half of
each split ($\sigma$ of \SigmaCalRange{} over splits; 0.48 without the type
correction). The raw data record neither the gap
between challenges nor correctness on our generators. Per-key
accuracy is a scenario assumption, drawn from a Beta distribution with
mean 84\% and SD 10 points ($\alpha=10.45$, $\beta=1.99$). The range follows the 50--84\% agreement reported for distorted
text~\cite{searles2023empirical}, which is not correctness. The gap is
exponential with mean 300\,s. 

\textit{Calibration.} The participants are split at random into a
calibration half and a held-out half, so the held-out rate tests
generalisation to new people. Because each participant solved only three
CAPTCHAs, the streams of 10 to 100 challenges are generated from the
model, and the held-out false-positive rate refers to these simulated
streams. Each threshold uses 4,000 calibration streams. The 1\% budget is
therefore nominal, because a quantile from about 6.7 tail streams does not
control the population rate. The tail thresholds depend on the few
fastest of 500 calibration participants, so we repeat the procedure over
20 random splits. The
first split uses 2,000 evaluation streams per profile and horizon, the
others 1,000. A misspecification analysis calibrates at the nominal
human model and evaluates held-out humans whose latency spread, accuracy
or gap differs from it.

\textit{Attacker profiles.} \emph{CRNN direct} submits after an automation
overhead of 0.3--1.5\,s with the accuracy measured in E1 at L2.
\emph{VLM direct} uses the latencies and accuracy measured in E4 at L2.
\emph{Fixed delay} adds a uniform 6--12\,s delay, with a 1\,s gap or a
human gap. \emph{Farm relay} uses the log-normal latency (median 14\,s,
third quartile 20\,s) of the services measured by Motoyama et
al.~\cite{motoyama2010recaptchas} and, since farm workers are human,
the human accuracy model. \emph{Pooled mimic} resamples latencies from
the pooled calibration data. \emph{Person mimic} samples from the
defender's own per-person model fitted to the calibration half, with the
solver's accuracy, with human accuracy, or with the \EtwoMimicAcc\%
accuracy of the E2 solver fine-tuned on 1,000 labels. The person mimic knows the defender's
fitted model, so it gives an upper bound on evasion. \emph{Rate-paced
mimic} is a person mimic that spaces its challenges just below $k_4$ per
hour. Direct, fixed-delay and farm profiles wait 1\,s between challenges
unless marked ``human gap'', and the pooled and person mimics use the
human gap. As a baseline, a \emph{rate limit} checks P4 alone with $k_4$
calibrated at the full 1\% budget. E5 rates are pooled over the 20
splits. Their range over splits, given in the text, is wider than
the pooled Wilson 95\% interval~\cite{wilson1927} (at most
$\pm\WilsonMaxHalf$ points).

\textit{Operating point, faults and sensitivity.} Because 4,000
calibration streams cannot resolve quantiles below $1/4{,}000$, a second
calibration uses 20,000 streams and nominal budgets of 0.05--0.2\% to find
the budget at which the full monitor realises 1\% on held-out humans.
Three telemetry faults of a SIEM integration are applied to the evaluation
streams at the nominal calibration: 20\% of events missing at random,
ingestion delays (exponential, mean 30\,s, events re-sorted) and keys shared
by two or five people. The rate bound is recalibrated for human gaps of
60\,s to 30\,min. The total-variation distance between the human and each
attacker distribution is estimated per statistic at $n=50$ from histograms
over 20,000 streams, which gives a lower bound on the distance of the
full streams.

\textit{Ethics.} The study uses a public, anonymised human dataset and
queries no deployed CAPTCHA service.
Because of their dual use, the trained solver weights are not released.

\section{Results}
\label{sec:results}

Each subsection names the research question it answers.

\subsection{RQ1: Cost of the Usual Defences for a Solver}
\label{sec:res-e1}

For RQ1, harder distortion helps little once the attacker trains on the
deployed level. A solver trained on that level reads \EoneInA\% of L0 and \EoneInD\% of L3
CAPTCHAs (seed range on L3 \EoneThreeRange\%).
Cross-level changes still cost accuracy. The L0 solver reads \EoneZeroOnThree\% of
L3 CAPTCHAs, and the L3 solver reads only \EoneThreeOnZero\% of L0. Font
changes cost \EoneFontDropMin{} to \EoneFontDropMax{} percentage points,
and no solver reads more than \EoneGoneMax\% of the G1 scheme.

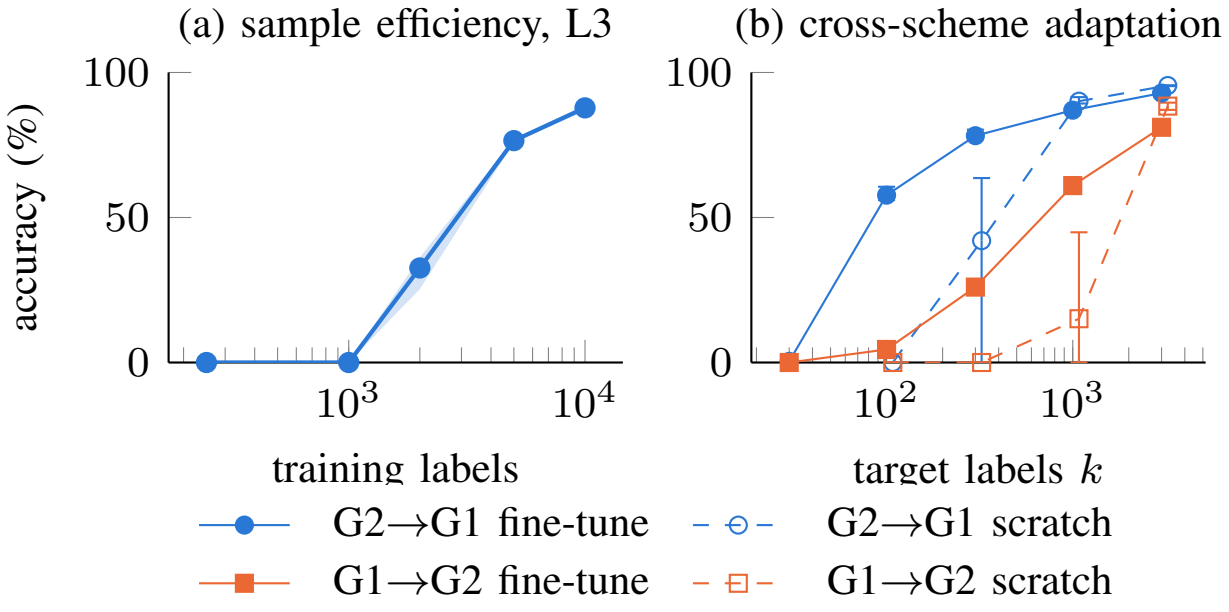
\begin{figure}[t]
\centering
\begin{tikzpicture}
\begin{groupplot}[group style={group size=2 by 1, horizontal sep=0.85cm}, width=0.535\columnwidth, height=3.5cm, xmode=log, ymin=0, ymax=100, ytick={0,50,100}, tick label style={font=\footnotesize}, label style={font=\footnotesize}, title style={font=\footnotesize, yshift=-1.0ex}, axis x line*=bottom, axis y line*=left]
\nextgroupplot[title={(a) sample efficiency, L3}, xlabel={training labels}, ylabel={accuracy (\%)}]
\addplot[draw=none, fill=pal0, fill opacity=0.2, forget plot] coordinates {(250,0.0) (1000,0.0) (2000,25.3) (5000,75.8) (10000,86.7) (10000,88.8) (5000,77.0) (2000,36.3) (1000,0.0) (250,0.0)} -- cycle;
\addplot[pal0, thick, mark=*, mark size=1.6pt] coordinates {(250,0.0) (1000,0.0) (2000,32.6) (5000,76.5) (10000,87.8)};
\nextgroupplot[title={(b) cross-scheme adaptation}, xlabel={target labels $k$}, legend columns=2, legend style={font=\footnotesize, draw=none, at={(-0.20,-0.42)}, anchor=north, column sep=6pt, row sep=0pt}, legend cell align=left]
\addplot[pal0, solid, mark=*, mark size=1.6pt, mark options={solid}, error bars/.cd, y dir=both, y explicit, error bar style={solid, line width=0.4pt}] coordinates {(30.0,0.4) += (0,0.2) -= (0,0.1) (100.0,57.7) += (0,2.9) -= (0,1.7) (300.0,78.2) += (0,2.1) -= (0,1.2) (1000.0,87.0) += (0,0.7) -= (0,1.0) (3000.0,92.9) += (0,0.2) -= (0,0.3)};
\addlegendentry{G2$\rightarrow$G1 fine-tune}
\addplot[pal0, dashed, mark=o, mark size=1.6pt, mark options={solid}, error bars/.cd, y dir=both, y explicit, error bar style={solid, line width=0.4pt}] coordinates {(108.0,0.0) += (0,0.0) -= (0,0.0) (324.0,42.0) += (0,21.6) -= (0,42.0) (1080.0,90.1) += (0,1.4) -= (0,0.8) (3240.0,95.5) += (0,0.1) -= (0,0.2)};
\addlegendentry{G2$\rightarrow$G1 scratch}
\addplot[pal1, solid, mark=square*, mark size=1.6pt, mark options={solid}, error bars/.cd, y dir=both, y explicit, error bar style={solid, line width=0.4pt}] coordinates {(30.0,0.0) += (0,0.0) -= (0,0.0) (100.0,4.5) += (0,0.7) -= (0,0.5) (300.0,26.0) += (0,2.6) -= (0,2.3) (1000.0,61.0) += (0,2.0) -= (0,2.2) (3000.0,81.1) += (0,0.8) -= (0,0.6)};
\addlegendentry{G1$\rightarrow$G2 fine-tune}
\addplot[pal1, dashed, mark=square, mark size=1.6pt, mark options={solid}, error bars/.cd, y dir=both, y explicit, error bar style={solid, line width=0.4pt}] coordinates {(108.0,0.0) += (0,0.0) -= (0,0.0) (324.0,0.0) += (0,0.0) -= (0,0.0) (1080.0,15.1) += (0,29.8) -= (0,15.1) (3240.0,88.4) += (0,1.2) -= (0,1.3)};
\addlegendentry{G1$\rightarrow$G2 scratch}
\end{groupplot}
\end{tikzpicture}
\caption{(a) E1b accuracy on L3 against the number of training labels. (b) E2 accuracy on the target scheme after fine-tuning a transferred solver or training from scratch on $k$ target labels ($k=0$ plotted at 30). Mean and range of three seeds.}
\label{fig:e2}
\end{figure}

A solver trained on one scheme reads almost none of another, and a few
purchased labels change this. With 100 labels, a transferred solver rises
from \EtwoGtwoGoneFtZero\% to \EtwoGtwoGoneFtHundred\% on G1, while a
solver trained from scratch on the same labels reads \EtwoGtwoGoneScHundred\%. Trained from scratch on L3, the solver needs thousands of
labels. It reads \EonebNC\% with 1,000 and \EonebNF\% with 10,000 labelled
CAPTCHAs (Fig.~\ref{fig:e2}). Scratch
training matches or beats fine-tuning on G1 from 1,000 labels
(\EtwoGtwoGoneScThousand\% against \EtwoGtwoGoneFtThousand\%) and on G2
from 3,000 labels (\EtwoGoneGtwoScThreeThousand\% against
\EtwoGoneGtwoFtThreeThousand\%), a lower bound for fine-tuning with
about 600 steps. At the 2026 prices of Section~\ref{sec:review}, 100 labels
cost \$\MktLabelLo{} to \$\MktLabelHi.

\label{sec:res-e3}

Adversarial CAPTCHAs fool the model they were computed against much more
than an independent solver. At $\epsilon=8/255$ the defender's own surrogate
reads \EthreeSurEight\% of the perturbed CAPTCHAs, while an independently
trained solver still reads \EthreeTrEight\%. The clean accuracy of the surrogate is \EthreeSurZero\%. Only at $\epsilon=16/255$, where the perturbation is
large (peak signal-to-noise ratio \EthreePsnrSixteen\,dB), does transfer accuracy drop to
\EthreeTrSixteen\% (range \EthreeTrSixteenRange\% over the three seed
pairs). A $3\times3$ median filter raises it to
\EthreeMedSixteen\%, and fine-tuning on 1,000 labelled adversarial
CAPTCHAs raises it to \EthreeFtSixteen\% while keeping \EthreeFtCleanSixteen\%
on clean CAPTCHAs. Rounding to 8 bits changes these accuracies by at most
\EthreeQuantDiff{} points. An adversarial CAPTCHA evaluated only against the defender's own model
is therefore less secure than that evaluation suggests.

\begin{table}[t]
\centering
\caption{E4 zero-shot exact-match accuracy (\%) with Wilson 95\% intervals on \VlmN{} CAPTCHAs per condition, and median latency per CAPTCHA (CRNN in batches of 500), against the E1 solvers trained on L2.}
\label{tab:e4}
\small
\setlength{\tabcolsep}{3pt}
\begin{tabular}{@{}lccc@{}}
\toprule
\textbf{Test set} & \textbf{Qwen3.5 9B} & \textbf{Gemma~3 4B} & \textbf{CRNN (L2)} \\
\midrule
L0 & \VlmAccQwenA{} (\VlmCIQwenA) & \VlmAccGemmaA{} (\VlmCIGemmaA) & \EoneLtwoOnA \\
L1 & \VlmAccQwenB{} (\VlmCIQwenB) & \VlmAccGemmaB{} (\VlmCIGemmaB) & \EoneLtwoOnB \\
L2 & \VlmAccQwenC{} (\VlmCIQwenC) & \VlmAccGemmaC{} (\VlmCIGemmaC) & \EoneInC \\
L3 & \VlmAccQwenD{} (\VlmCIQwenD) & \VlmAccGemmaD{} (\VlmCIGemmaD) & \EoneTwoOnThree \\
G1 & \VlmAccQwenG{} (\VlmCIQwenG) & \VlmAccGemmaG{} (\VlmCIGemmaG) & \EoneGoneC \\
\midrule
latency (s) & \VlmLatQwenC & \VlmLatGemmaC & \EoneMsSec \\
\bottomrule
\end{tabular}
\end{table}

A local VLM reads many of these CAPTCHAs without any training. Qwen3.5
reads \VlmAccQwenA\% of L0 and \VlmAccQwenC\% of L2. On the G1 scheme it
reads \VlmAccQwenG\%, while every CRNN trained on G2 reads at most
\EoneGoneMax\%.
VLM accuracy falls with each hardening level (Table~\ref{tab:e4}). A CRNN trained on the deployed level is more accurate on
that level, but the zero-shot model needs no labels for a new scheme, and E1 and E2
show that such labels are costly.

\subsection{RQ2: Detecting Solvers Within a 1\% False-Positive Budget}
\label{sec:res-e5}

\begin{table}[t]
\centering
\caption{Share of keys flagged (\%) after $n$ challenges per key (20 splits; thresholds calibrated per $n$). First: property that fires first most often at $n=50$. RL: share flagged by a rate limit alone at $n=50$. Solves/h: correct solves per key and hour without the monitor.}
\label{tab:e5}
\footnotesize
\setlength{\tabcolsep}{1.4pt}
\begin{tabular}{@{}lrrrrrcrr@{}}
\toprule
\textbf{Profile} & $\boldsymbol{n{=}10}$ & \textbf{20} & \textbf{30} & \textbf{50} & \textbf{100} & \textbf{first} & \textbf{RL} & \textbf{solves/h} \\
\midrule
Human, held-out & 1.0 & 1.2 & 1.8 & 3.3 & 5.3 & P6 & 0.7 & 9.7 \\
\midrule
CRNN, direct & 100.0 & 100.0 & 100.0 & 100.0 & 100.0 & P1 & 100.0 & 1,876 \\
Gemma~3, direct & 52.5 & 43.6 & 100.0 & 100.0 & 100.0 & P4 & 100.0 & 410 \\
Qwen3.5, direct & 100.0 & 100.0 & 100.0 & 100.0 & 100.0 & P1 & 100.0 & 1,142 \\
Delay 6--12\,s & 2.8 & 2.6 & 100.0 & 100.0 & 100.0 & P4 & 100.0 & 327 \\
Delay, human gap & 2.8 & 2.6 & 3.2 & 3.1 & 2.9 & P3 & 1.0 & 11 \\
\midrule
Farm relay & 5.0 & 10.3 & 100.0 & 100.0 & 100.0 & P4 & 100.0 & 177 \\
Farm, human gap & 5.0 & 10.3 & 16.9 & 32.6 & 60.2 & P6 & 0.6 & 9.6 \\
Pooled, solver acc. & 13.7 & 25.2 & 36.3 & 57.3 & 83.7 & P6 & 0.7 & 11 \\
Pooled, human acc. & 13.7 & 24.8 & 36.8 & 57.1 & 83.8 & P6 & 0.7 & 9.6 \\
\midrule
Person, solver acc. & 0.7 & 0.7 & 0.8 & 0.8 & 0.7 & -- & 0.9 & 11 \\
Person, human acc. & 0.7 & 0.6 & 0.9 & 0.8 & 0.8 & -- & 0.8 & 9.6 \\
Person, rate-paced & 0.6 & 0.7 & 0.7 & 0.6 & 0.6 & -- & 100.0 & 21 \\
Person, E2 acc. & 0.7 & 0.7 & 0.8 & 0.8 & 0.7 & -- & 0.9 & 10.0 \\
\bottomrule
\end{tabular}

\end{table}

For RQ2, the monitor catches every bot that does not slow down to a human
pace. Without the dispersion check P6, it also stays within the 1\% budget
on people. Table~\ref{tab:e5} gives the share of keys flagged for each
attacker. All human rates refer to streams generated from the human model.

\textit{Bots without added delays.} The neural-solver bots answer faster
than any person. The latency floor P1 flags the CRNN and Qwen3.5 bots
after a median of \MedAlarmCrnnFifty{} and \MedAlarmQwenFifty{}
challenges. The slower Gemma~3 bot passes P1. It submits too many
challenges per hour, so the rate bound P4 flags it after a median of
\MedAlarmGemmaFifty{} challenges. P4 also flags bots and farm relays that
wait only one second between challenges. It needs at least 30 challenges
per key, because for shorter streams the calibrated hourly limit equals
the stream length.

\textit{False positives on people.} Without P6, the monitor flags
\EfiveHumNoSixFifty\% of held-out people at $n=50$ and
\EfiveHumNoSixHundred\% at $n=100$. With P6, the rate rises to
\EfiveHumFifty\% at $n=50$. The cause is the human model, which estimates
each person's spread of solving times from only three solves. In
\EfiveSigUpSplits{} of the \EfiveBigSplits{} splits above 1\%, the
held-out people vary more than the calibration people, and P6 fires.

\textit{A stricter calibration.} Calibrated on \RealCalStreams{} streams
at a nominal budget of \RealBudget\%, the full monitor flags \RealHum\% of
held-out people at $n=50$, within the budget. It still flags \RealCrnn\%
of the CRNN and Qwen3.5 bots, \RealPool\% of pooled mimics and
\RealFarm\% of farm relays that keep a human pace.

\textit{Bots with a human pace.} A bot that waits 6 to 12\,s before each
answer and pauses between challenges as long as people do is flagged in
only \EfiveDelayGapFifty\% of keys. Its solving times vary enough to pass
the regularity check P3. Bots that copy the solving times of many people
behave differently. One key then mixes the habits of many people, so its
solving times vary more than those of one person. At $n=50$, P6 flags
\EfivePoolFullFifty\% of these pooled mimics and \EfiveFarmGapFifty\% of
human-paced farm relays. A rate limit alone flags only
\RlPoolFullFifty\% of pooled mimics, so this detection comes from P6.

\textit{Robustness.} If people's solving times vary more than the model
assumes ($\sigma=0.48$, the value without the type correction), the
false-positive rate rises to \MisSigHiFifty\%,
mostly through P6. If people receive a challenge every minute instead of
every five minutes, P4 flags \MisGapLoFifty\% of them. With 20\% of events
missing or ingestion delays of 30\,s, the false-positive rate without P6
stays at \FltMissHumFive\% and \FltDelayHumFive\%, and every CRNN bot is
still flagged. Section~\ref{sec:discussion} discusses keys shared by
several people.

\subsection{RQ3: Bots That Imitate Human Timing}
\label{sec:res-evasion}

For RQ3, a bot that imitates the solving times of one person is flagged
no more often than a person. This person mimic draws its solving times
from the same per-person model that generates the human streams. It is
flagged in \EfivePersFullFifty\% of keys at $n=50$, the level of a person.

The estimated total-variation distances explain why. If the person mimic
also matches human accuracy, no statistic of its keys differs from the
human one by more than \TvPersHum. Two samples of people differ by
\TvNoise, so the difference is noise and Proposition~\ref{prop:indist}
applies. With the solver's higher accuracy, only the count of correct
answers differs (\TvPersFullAcc). The accuracy bound P5 cannot use this.
People differ in accuracy around a mean of 84\%, so the calibrated bound
equals the horizon ($a_5=\AFiveFifty$ at $n=50$) and never fires. If all
people had the same accuracy, P5 would flag \HomPersFullHundred\% of these
bots at $n=100$, but also \HomHumHetHundred\% of people whose accuracy
varies.

Dispersion separates the other mimics from single people. It separates
pooled mimics (\TvPoolSd) and farm relays (\TvFarmSd), which P6 uses. It
separates fixed-delay bots completely (\TvDelaySd), because their solving
times vary too little. P6 bounds the spread only from above, and we did
not test a lower bound.

\textit{Per-key capacity.} A bot that passes all six checks is still
limited by the rate bound P4, which keeps running after the $n$-th event.
At $n=50$, P4 allows $k_4=\KFourFifty$ challenges per key and hour, or at
most \TputBound{} correct solves. A direct solver on a key without a limit
makes \TputDirect. A campaign of one million solves per day then needs
\KeysBound{} keys instead of \KeysNoMon. If each key is a static
residential IP address (\$\MktIpLo{} to \$\MktIpHi{} per month at two
providers in October 2026), these keys cost \$\MktKeysLo{} to
\$\MktKeysHi{} per day. Buying one million text solves from a solving
service costs \$\MktBuyLo{} to \$\MktBuyHi. These figures assume that
people answer a challenge about every five minutes. With gaps of one
minute or 30 minutes, the attacker needs \GapKeysOneMin{} or
\GapKeysThirtyMin{} keys. They are a capacity requirement under these
assumptions, not a measured attack cost.

\section{Discussion}
\label{sec:discussion}

\textit{Implications for defenders.} The monitor reads only telemetry that a
SIEM already receives. Its enforced rate limit divides the capacity per
key by about \BoundRatio{}. If keys are cheap to rotate, this bound costs the
attacker little, and if keys are bound to verified identities or devices,
it costs more. Detection then depends on how many keys or
attestation tokens the attacker can obtain, as studies of environment authenticity and tokens
suggest~\cite{ousat2026brokengates,davidson2024rfc9576,meunier2026webbotauth}.

\textit{Keys shared by several people.} Many people can share one IP
address behind a network address translator (NAT), and P4 then counts
the challenges of all of them. In our fault experiment it flags
\FltShTwoHumFive\% of keys shared by two people and \FltShFiveHumFive\% of keys
shared by five. A site can reduce this in three ways. It can use
accounts or sessions as keys instead of IP addresses, so that one key
again represents one person. For keys that must stay IP-based, it can
scale $k_4$ with the number of distinct accounts or sessions seen behind
the address in the past hour, which lets an attacker with many accounts
raise its own cap. For known enterprise and mobile ranges, P4 can
alert without enforcement. These options were not evaluated.

\textit{Threats to validity.} The main limitation is the human model. Its
latencies were measured on the CAPTCHAs of Searles et
al.~\cite{searles2023empirical}, which differ from G2, by crowd workers who
solved only three text CAPTCHAs each. Long-session variation is therefore estimated, not observed. Human accuracy and the gap between challenges are also modelled. The false-positive rate of P6 depends most on
these choices, and it needs validation on long human sessions. The farm parameters
date from 2010, and the attacker overhead of 0.3--1.5\,s is assumed. The solver is small and unaugmented, so E1 may overstate cross-level
and cross-font losses. The generators are
synthetic, E3 uses single-surrogate PGD, and no person solved G2, so E1--E3
measure resistance to the evaluated solvers only. 
\section{Conclusion}
\label{sec:conclusion}

In this paper, we studied server-side detection of automated CAPTCHA
solving. For RQ1, training on the deployed
level, a few purchased labels or fine-tuning on adversarial samples
recovers much of the accuracy that the usual defences remove. For RQ2, a runtime monitor calibrated on a
model of public human data flags every bot that does not slow down to a
human pace within 30 challenges per key, at a held-out false-positive rate
of \EfiveHumNoSixFifty\%.  For RQ3, a bot that
samples a per-person latency model and matches human accuracy is flagged
by any detector over the same records only at the false-positive rate
(Proposition~\ref{prop:indist}). Only the rate cap then remains, and one
million solves per day need \KeysBound{} keys instead of \KeysNoMon. Future
work will validate the human model on long solving sessions, test a lower
dispersion bound, and deploy the monitor on SIEM telemetry.

\section*{Acknowledgment}
A generative AI tool (Anthropic's Claude) assisted with the literature
search and the drafting of the paper. The authors reviewed all content and
take full responsibility for it. This work has received funding from the
European Union's Horizon Europe research and innovation programme under
grant agreement No 101309530 (CyberINTEL-X).

\bibliographystyle{IEEEtran}
\bibliography{refs_extra,refs_lit}

\end{document}